\documentclass[11pt]{amsart}
\usepackage[a4paper,margin=2.8cm]{geometry}
\usepackage{amsmath,amssymb,amsthm}
\usepackage{booktabs}
\usepackage[colorlinks=true,linkcolor=blue,citecolor=blue,urlcolor=blue]{hyperref}

\newtheorem{theorem}{Theorem}[section]
\newtheorem{lemma}[theorem]{Lemma}
\newtheorem{proposition}[theorem]{Proposition}
\newtheorem{corollary}[theorem]{Corollary}
\theoremstyle{definition}
\newtheorem{definition}[theorem]{Definition}
\theoremstyle{remark}
\newtheorem{remark}[theorem]{Remark}
\newtheorem{question}[theorem]{Question}

\newcommand{\F}{\mathbb F}
\newcommand{\PP}{\mathbb P}
\newcommand{\E}{\mathbb E}
\newcommand{\one}{\mathbf 1}
\newcommand{\Nx}{N_{\mathrm{ext}}}
\newcommand{\GRS}{\mathrm{GRS}}
\newcommand{\ba}{\mathbf a}
\newcommand{\cS}{\mathcal S}

\begin{document}

\title[Equidistribution of quadratic characters and self-dual GRS codes]{Equidistribution
of quadratic characters at the roots of a polynomial, and self-dual
generalized Reed--Solomon codes}

\author{Witold Sikora}
\address{Faculty of Mathematics and Computer Science, Jagiellonian University,
{\L}ojasiewicza 6, 30-348 Krak\'ow, Poland}
\email{witold.sikora@student.uj.edu.pl}

\subjclass[2020]{Primary 94B05, 11T24; Secondary 11T71, 11F11}
\keywords{MDS self-dual code, generalized Reed--Solomon code, quadratic
character, character sum, Weil bound, equidistribution, Paley tournament}

\date{December 2026}

\begin{abstract}
A generalized Reed--Solomon (GRS) code with evaluation set
$A\subseteq\F_q$ can be made self-dual exactly when the quadratic
characters $\eta(P'(a))$, $a\in A$, are all equal, where
$P=\prod_{a\in A}(x-a)$; extended GRS codes satisfy a similar criterion. We
study the joint distribution of these $n=|A|$ signs for a random $n$-set
$A$. Their product is fixed,
and we prove that, apart from this one constraint, they are
equidistributed, with relative error at most $2^{-n/2-1}$ whenever
$n\le\sqrt q/7$. As a consequence, MDS self-dual codes of every admissible
length $L$ exist over $\F_q$ as soon as $q\ge16L^2$, and asymptotically as
soon as $q\ge(4+o(1))L^2$; the explicit thresholds known before were
exponential in $L$. We also count the evaluation sets of self-dual GRS
codes asymptotically for all lengths up to order $\sqrt q$; such counts
were known before only for $n=o(q^{1/4})$.

The proof writes the distribution of the signs as a sum of character sums
of polynomials and bounds them by Weil's bound. The key point is a
symmetry that allows us to work only with polynomials of degree at most
$n/2$. The same expansion gives exact results: closed formulas for small
lengths, including length $8$, where the count is governed by the numbers
of points on elliptic curves; an exact relation between GRS and extended
GRS codes of the same length; and, for every odd $q$, the complete list of
lengths up to $14$ of self-dual GRS and extended GRS codes. Every
admissible length occurs except for seven pairs $(q,L)$, all with
$q\le L+5$. For four of these pairs we exhibit MDS self-dual codes that are
neither GRS nor extended GRS codes.
\end{abstract}

\maketitle

\section{Introduction}\label{sec:intro}

\subsection{MDS self-dual codes}

Let $q$ be a prime power. A linear code $C\subseteq\F_q^L$ of dimension $k$
is \emph{MDS} (maximum distance separable) if its minimum distance equals
$L-k+1$, the largest value allowed by the Singleton bound. It is
\emph{self-dual} if $C=C^\perp$ for the standard inner product. MDS
self-dual codes are used, for instance, in linear secret sharing
schemes~\cite{CDG,DMS}, and codes contained in their duals give quantum
error-correcting codes~\cite{KKKS}. An MDS
self-dual code has parameters $[L,L/2,L/2+1]$, so its parameters are
determined by its length, and the central question is the following: for
which lengths $L$ does an MDS self-dual code of length $L$ over $\F_q$
exist? This question has been studied extensively; see~\cite{GG,JX,Yan,
ZF,FZXF,WZL} and the references there. For even $q$ it is completely
answered~\cite{GG}. Throughout this paper, $q$ is odd.

Two restrictions are classical. First, a self-dual code of length $L$ over
$\F_q$ can exist only if $L$ is even and, when $q\equiv3\pmod4$, $L$ is
divisible by $4$ (Remark~\ref{rem:admissible}). We call such lengths
\emph{admissible}. Second, most known constructions of MDS self-dual
codes use generalized Reed--Solomon (GRS) codes or extended GRS codes,
whose lengths are at most $q+1$. For these codes, self-duality has an
arithmetic criterion. Let $\eta$ denote the quadratic character of $\F_q$.
For a finite set $A\subseteq\F_q$ we write
\[
P_A(x)=\prod_{b\in A}(x-b),\qquad\text{so that}\qquad
P_A'(a)=\prod_{b\in A\setminus\{a\}}(a-b)\quad(a\in A).
\]
The following criteria hold for a set $A$ of $n$ elements
(Lemma~\ref{lem:criteria}). Jin and Xing~\cite{JX} and Yan~\cite{Yan}
proved that the conditions are sufficient, and Zhang and Feng~\cite{ZF}
proved that they are necessary.
\begin{itemize}
\item If $n$ is even, then some GRS code of length $n$ with evaluation set
$A$ is self-dual if and only if $\eta(P_A'(a))$ is the same for all
$a\in A$.
\item If $n$ is odd, then some extended GRS code of length $n+1$ with
evaluation set $A$ is self-dual if and only if $\eta(-P_A'(a))=1$ for all
$a\in A$.
\end{itemize}
So the existence of self-dual GRS codes is a question about the quadratic
characters of $P_A'$ at the roots of $P_A$.

Most of the literature constructs special sets $A$, such as multiplicative
subgroups, their cosets, or additive subgroups, for which these characters
can be computed. This yields MDS self-dual codes of many special lengths.
For a length that is not of a special form, the known results are of a
different kind. Jin and Xing~\cite{JX} proved that, for $q\equiv1\pmod4$,
every even length $L$ is attained once $q$ is sufficiently large, with a
threshold that is exponential in $L$. Their argument uses sets $A$ in which all differences are squares, that is,
cliques of the Paley graph. Later work improved the constant~\cite{WZL},
but not the exponential growth. As Li and Zhou observe~\cite{LZ}, this is
the classical threshold for the existence of such cliques. For
$q\equiv3\pmod4$ we know of no explicit threshold stated in the literature
on these codes; the character-sum argument behind the clique bound, applied
to subtournaments of the Paley tournament, would again give one that is
exponential in $L$. Li and Zhou~\cite{LZ} recently obtained asymptotic
counts of the sets $A$ above for $n=o(q^{1/4})$; their proof gives the
relative error $O(n^2/\sqrt q)$. Their counts imply existence when $n$ is large and
$q\ge Cn^4$, but neither the constant $C$ nor the lower bound on $n$ is
explicit.

\subsection{The signs at the roots}

Let $\ba=(a_1,\dots,a_n)$ be a uniformly random tuple of distinct elements
of $\F_q$, write $P=P_{\{a_1,\dots,a_n\}}$, and put
\[
\tau_i=\eta\bigl(P'(a_i)\bigr)\in\{1,-1\}\qquad(1\le i\le n).
\]
The signs $\tau_1,\dots,\tau_n$ are not independent. Each pair $i<j$
contributes the factor $(a_i-a_j)(a_j-a_i)=-(a_i-a_j)^2$ to the product
$\prod_iP'(a_i)$. Hence
\begin{equation}\label{eq:constraint}
\prod_{i=1}^n\tau_i=\eta(-1)^{\binom n2}
\end{equation}
for every $\ba$. Call a vector $\varepsilon\in\{1,-1\}^n$
\emph{consistent} if $\prod_i\varepsilon_i=\eta(-1)^{\binom n2}$. Thus
$\tau$ is always consistent, and there are $2^{n-1}$ consistent vectors.
Our main theorem says that, for $n$ up to order $\sqrt q$, the vector
$\tau$ is distributed almost uniformly over them.

\begin{theorem}\label{thm:main}
Let $q$ be an odd prime power, and let $2\le n\le\sqrt q/7$. Let $\ba$ be
a uniformly random tuple of $n$ distinct elements of $\F_q$. Then for every
consistent vector $\varepsilon$,
\[
\Bigl|\,2^{n-1}\Pr[\tau=\varepsilon]-1\Bigr|\le2^{-n/2-1}.
\]
\end{theorem}

Theorem~\ref{thm:main} is a special case of Theorem~\ref{thm:equid}.
That theorem gives an explicit error bound for all $n$ up to about
$2\sqrt q$, and the bound is smaller than the main term for $n$ up to
about $\sqrt q/2$. To state its consequences, let $N(n,q)$ denote the
number of $n$-sets $A\subseteq\F_q$ such that $\eta(P_A'(a))$ does not
depend on $a\in A$. Let $c_{n,q}\in\{0,1,2\}$ be the number of consistent
vectors among the two constant vectors; it is computed in
Section~\ref{sec:prelim}.

\begin{corollary}\label{cor:count-intro}
Let $q$ be an odd prime power and $2\le n\le\sqrt q/7$. Then
\[
N(n,q)=\bigl(1+\delta\bigr)\,c_{n,q}\,2^{1-n}\binom qn\qquad\text{with }|\delta|\le2^{-n/2-1}.
\]
\end{corollary}

By the criteria above, $N(L,q)$ is the number of evaluation sets of
self-dual GRS codes of even length $L$. Corollary~\ref{cor:count} also
counts the evaluation sets of self-dual extended GRS codes. The main term
is what one would predict if the signs $\tau_i$ were independent fair
coins conditioned on~\eqref{eq:constraint}. Since the relative error is
less than $1$, we obtain existence results. To state the sharpest one, put
\[
f(n)=\Bigl\lfloor\frac n2\Bigr\rfloor-1+\sqrt{\Bigl\lceil\frac n2\Bigr\rceil}\qquad(n\ge2),
\]
so that $f(n)=n/2+O(\sqrt n)$.

\begin{theorem}\label{thm:exist}
Let $q$ be an odd prime power, and let $L\ge2$ be an admissible length.
If $\sqrt q\ge4f(L)+1$, and in particular if $q\ge16L^2$, then there is a
self-dual GRS code of length $L$ over $\F_q$. In particular, there is an
MDS self-dual code of length $L$ over $\F_q$.
\end{theorem}

The condition $\sqrt q\ge4f(L)+1$ reads $q\ge(2L+O(\sqrt L))^2$; for
instance, for $L=14$ it asks for $q\ge1267$. Theorem~\ref{thm:exist}
replaces the exponential thresholds discussed above by a quadratic one, and
it treats both residue classes of $q$ modulo $4$. The constant $4$ in
$q\ge(4+o(1))L^2$ is the limit of our method (Remark~\ref{rem:limit}).
Numerical experiments suggest that the equidistribution persists well
beyond this range (Section~\ref{sec:final}).

\subsection{Exact results}

The expansion behind Theorem~\ref{thm:main} is exact. When $n$ is small,
only character sums of polynomials of small degree occur, and these can be
evaluated. Let $\Nx(n,q)$ denote the number of $n$-sets $A\subseteq\F_q$
such that $\eta(-P_A'(a))=1$ for all $a\in A$. By the criteria above, for
odd $n$ this is the number of evaluation sets of self-dual extended GRS
codes of length $n+1$.

The projective line relates the two kinds of codes.

\begin{theorem}\label{thm:proj-intro}
Let $q$ be an odd prime power, and let $m$ be even with $2\le m\le q+1$.
Then
\[
m\,N(m,q)=(q+1-m)\,\Nx(m-1,q).
\]
In particular, for every even $L\le q$, a self-dual GRS code of length $L$
over $\F_q$ exists if and only if a self-dual extended GRS code of length
$L$ over $\F_q$ exists.
\end{theorem}

The second statement is close to a result of Fang, Zhang, Xia and
Fu~\cite{FZXF}. They showed that every self-dual extended GRS code of
length less than $q+1$ can be obtained from a self-dual GRS code of the
same length, which is one of the two implications. As far as we know,
the identity itself is new.

The numbers $N(n,q)$ are polynomials in $q$ for $n\le6$
(Table~\ref{tab:small}). The first length at which arithmetic enters is
$8$.

\begin{theorem}\label{thm:N7-intro}
For every odd prime $p$, the number of evaluation sets of self-dual
extended GRS codes of length $8$ over $\F_p$ is
\[
N(7,p)=\frac{p(p-1)}{322560}\Bigl(p^5-20p^4+120p^3+g(p)-35\,b(p)\Bigr),
\]
where $g(p)=-860p^2+6154p-13005$ if $p\equiv1\pmod4$,
$g(p)=-20p^2-566p-405$ if $p\equiv3\pmod4$, and $b(p)$ is the
coefficient of $x^p$ in the power series
\[
x\prod_{m\ge1}\bigl(1-x^{2m}\bigr)^{12}=\sum_{m\ge1}b(m)\,x^m=x-12x^3+54x^5-88x^7+\cdots.
\]
The number of evaluation sets of self-dual GRS codes of length $8$ is
$N(8,p)=\frac{p-7}8N(7,p)$.
\end{theorem}

The numbers $b(p)$ enter through the number of points on the elliptic
curves $y^2=x(x-1)(x-\lambda)$ over $\F_p$. With $x=e^{2\pi iz}$, the
series above is the newform $f_6$ of weight $6$ on $\Gamma_0(4)$, usually
written $\eta(2z)^{12}$ in terms of Dedekind's eta function; we avoid that
notation, since $\eta$ denotes the quadratic character.

Finally, we determine which lengths up to $14$ occur.

\begin{theorem}\label{thm:classif-intro}
Let $q$ be an odd prime power, and let $L$ be even with $4\le L\le14$ and
$L\le q+1$. Then there is a self-dual GRS code or a self-dual extended GRS
code of length $L$ over $\F_q$ if and only if $L$ is admissible and
$(q,L)$ is not one of the seven pairs
\[
(5,4),\ (9,8),\ (11,8),\ (13,8),\ (13,10),\ (13,12),\ (17,14).
\]
\end{theorem}

The proof combines Theorem~\ref{thm:equid} for large $q$, an explicit
version of the expansion for moderate $q$, and exhaustive computation for
small $q$; it is computer-assisted, in exact integer arithmetic. At the
pair $(5,4)$ there is no MDS self-dual code of any kind. At the pairs
$(9,8)$, $(11,8)$, $(13,8)$ and $(13,10)$, MDS self-dual codes exist, but
they are not GRS or extended GRS codes (Remark~\ref{rem:exceptions}), so
for these pairs the obstruction is specific to GRS codes. All seven
exceptional pairs satisfy $L+1\le q\le L+5$.

\subsection{The method}

The proof of Theorem~\ref{thm:main} starts from the Fourier expansion of
the event $\tau=\varepsilon$. For $I\subseteq[n]$, write
$\tau_I=\prod_{i\in I}\tau_i$ and $\varepsilon_I=\prod_{i\in I}\varepsilon_i$.
Then
\[
\Pr[\tau=\varepsilon]=2^{-n}\sum_{I\subseteq[n]}\varepsilon_I\,\E[\tau_I].
\]
The terms $I=\emptyset$ and $I=[n]$ give the main term $2^{1-n}$, so the
task is to show that all other correlations $\E[\tau_I]$ are small. Three
observations do this.
\begin{itemize}
\item \emph{A correlation is the character of a resultant.} Let $S$ be the
set of the points $a_i$ with $i\in I$, and let $W$ be the set of the other
points. In $\tau_I$, each pair of points of $S$ contributes
$\eta(-(a_i-a_j)^2)=\eta(-1)$, so the pairs inside $S$ contribute only a
sign. What remains is the quadratic character of
$\prod_{a\in S,\,b\in W}(a-b)$, a resultant of $P_S$ and $P_W$.
\item \emph{Averaging over one set gives an elementary symmetric function.}
For fixed $W$, the character of this resultant is the product of the signs
$\eta(P_W(a))$ over $a\in S$. Averaging over $S$ therefore gives an
elementary symmetric function of the signs $\eta(P_W(x))$, $x\notin W$.
Weil's bound says that these signs nearly cancel, and the elementary
symmetric functions of such a vector are small (Lemma~\ref{lem:esym}).
\item \emph{One may average over the larger set.} Since
$\eta(a-b)=\eta(-1)\eta(b-a)$, exchanging $S$ and $W$ changes the
character of the resultant only by a sign. So we may fix the smaller of the
two sets, which has at most $n/2$ elements, and average over the larger
one. The saving is then raised to a power at least $n/2$, while the loss in
Weil's bound depends only on the smaller set.
\end{itemize}
The first two observations are also the starting point of Li and
Zhou~\cite[Section~5]{LZ}, who prove a bound of the same shape as
Lemma~\ref{lem:esym} with an unspecified constant~\cite[Lemma~5.3]{LZ}. Their argument averages
over $S$ for every $I$, without the exchange. The terms with $|I|=1$ then
limit the relative error to order $n^2/\sqrt q$, which is why their
asymptotics require $n=o(q^{1/4})$. The exchange is what makes the method
work up to $n$ of order $\sqrt q$. It yields an error that is explicit and
exponentially small in $n$, and the same proof gives the joint
distribution of all $n$ signs, not only the number of sets on which they
are constant.

When $q\equiv3\pmod4$, the relation $a\to b$ if $\eta(b-a)=1$ defines the
Paley tournament on $\F_q$, and $\eta(P_A'(a))=(-1)^{d^+(a)}$, where
$d^+(a)$ is the out-degree of $a$ in the subtournament induced on $A$. So
$N(n,q)$ counts the $n$-sets of the Paley tournament in which all
out-degrees have the same parity, and for $q\equiv1\pmod4$ the same holds
for the Paley graph. This is the point of view of~\cite{LZ}. In the
companion paper~\cite{SK}, an exact identity for such parity conditions is
proved for all tournaments. For $q\equiv3\pmod4$, applied to the Paley
tournament, it bounds $N(n,q)$ for every $n$, including the range
$n\gg\sqrt q$ not covered here (Remark~\ref{rem:large-n}). The Fourier
expansion used in the present paper is the arithmetic counterpart of that
identity.

\subsection{Organisation}
\begin{itemize}
\item Section~\ref{sec:prelim} collects the coding-theoretic criteria and
the consequences of the constraint~\eqref{eq:constraint}.
\item Section~\ref{sec:expansion} proves the exact expansion.
\item Section~\ref{sec:equid} proves Theorem~\ref{thm:equid}, which
contains Theorem~\ref{thm:main}, together with
Corollary~\ref{cor:count-intro} and Theorem~\ref{thm:exist}.
\item Section~\ref{sec:proj} proves Theorem~\ref{thm:proj-intro}.
\item Section~\ref{sec:exact} gives the exact counts, including
Theorem~\ref{thm:N7-intro}.
\item Section~\ref{sec:classif} proves Theorem~\ref{thm:classif-intro}.
\item Section~\ref{sec:final} contains numerical observations and open
problems.
\end{itemize}

\section{Preliminaries}\label{sec:prelim}

Throughout, $q$ is an odd prime power, $\eta$ is the quadratic character
of $\F_q$, extended by $\eta(0)=0$, and $\kappa=\eta(-1)$. Thus $\kappa=1$
if $q\equiv1\pmod4$ and $\kappa=-1$ if $q\equiv3\pmod4$. For a finite set
$A\subseteq\F_q$, the polynomial $P_A$ is as in the introduction.

\subsection{GRS codes and the criteria}
Let $A=\{a_1,\dots,a_n\}\subseteq\F_q$ consist of $n$ distinct elements,
let $v=(v_1,\dots,v_n)\in(\F_q^*)^n$, and let $1\le k\le n$. The
\emph{generalized Reed--Solomon code} $\GRS_k(A,v)$ is the set of the
vectors $(v_1f(a_1),\dots,v_nf(a_n))$, where $f$ runs over the polynomials
in $\F_q[x]$ of degree less than $k$. The \emph{extended} code
$\GRS_k(A,v,\infty)$ is obtained by appending to each such vector the
coefficient of $x^{k-1}$ in $f$. These are MDS codes with parameters
$[n,k]$ and $[n+1,k]$, respectively. We call $A$ the \emph{evaluation set}
of both codes.

\begin{lemma}[\cite{JX,Yan,ZF}]\label{lem:criteria}
Let $A\subseteq\F_q$ be a set of $n$ elements.
\begin{enumerate}
\item Let $n$ be even. There is a vector $v$ such that $\GRS_{n/2}(A,v)$ is
self-dual if and only if $\eta(P_A'(a))$ is the same for all $a\in A$.
\item Let $n$ be odd. There is a vector $v$ such that
$\GRS_{(n+1)/2}(A,v,\infty)$ is self-dual if and only if
$\eta(-P_A'(a))=1$ for all $a\in A$.
\end{enumerate}
\end{lemma}

The sufficiency of these conditions was proved by Jin and Xing~\cite{JX}
and by Yan~\cite{Yan}, respectively. For the equivalences as stated, see
Zhang and Feng~\cite{ZF}.

\begin{definition}\label{def:N}
For $n\ge1$, let $N(n,q)$ be the number of $n$-sets $A\subseteq\F_q$ such
that $\eta(P_A'(a))$ does not depend on $a\in A$. Let $\Nx(n,q)$ be the
number of $n$-sets $A\subseteq\F_q$ such that $\eta(-P_A'(a))=1$ for all
$a\in A$.
\end{definition}

By Lemma~\ref{lem:criteria}, $N(L,q)$ is the number of evaluation sets of
self-dual GRS codes of even length $L$, and $\Nx(L-1,q)$ is the number of
evaluation sets of self-dual extended GRS codes of even length $L$.

\begin{remark}[Admissible lengths]\label{rem:admissible}
Let $C$ be a self-dual code of length $L$ over $\F_q$. Then
$\dim C=L-\dim C$, so $L$ is even. Every vector of $C$ is isotropic for the
quadratic form $x_1^2+\dots+x_L^2$, and $C$ has dimension $L/2$, so this
form is hyperbolic. A hyperbolic form in $L$ variables has discriminant
$(-1)^{L/2}$ modulo squares, while the discriminant of
$x_1^2+\dots+x_L^2$ is $1$. Hence $(-1)^{L/2}$ is a square in $\F_q$. If
$q\equiv3\pmod4$, then $-1$ is not a square, and therefore $L\equiv0\pmod
4$.
\end{remark}

\subsection{Consequences of the constraint}

Let $A$ be an $n$-set, and multiply the numbers $P_A'(a)$ over $a\in A$.
Each pair $\{a,b\}\subseteq A$ contributes $(a-b)(b-a)=-(a-b)^2$. Hence
\begin{equation}\label{eq:constraint2}
\prod_{a\in A}\eta\bigl(P_A'(a)\bigr)=\kappa^{\binom n2}.
\end{equation}
This is the constraint~\eqref{eq:constraint} of the introduction. Recall
that a vector $\varepsilon\in\{1,-1\}^n$ is \emph{consistent} if
$\prod_i\varepsilon_i=\kappa^{\binom n2}$.

\begin{definition}\label{def:c}
Let $c_{n,q}\in\{0,1,2\}$ be the number of consistent vectors among the
two constant vectors $(1,\dots,1)$ and $(-1,\dots,-1)$ of length $n$.
\end{definition}

The vector $(1,\dots,1)$ is consistent exactly when
$\kappa^{\binom n2}=1$. The vector $(-1,\dots,-1)$ is consistent exactly
when $(-1)^n=\kappa^{\binom n2}$. If $n$ is odd, the two constant vectors
have different products, so exactly one of them is consistent. If $n$ is
even, both have product $1$, so both are consistent when
$\kappa^{\binom n2}=1$ and neither is consistent otherwise. For
$q\equiv3\pmod4$, the sign $\kappa^{\binom n2}=(-1)^{\binom n2}$ equals $1$
for $n\equiv0,1\pmod4$ and $-1$ for $n\equiv2,3\pmod4$. This gives the
following table.
\begin{center}
\begin{tabular}{lccc}
\toprule
& $n$ odd & $n\equiv0\pmod4$ & $n\equiv2\pmod4$\\
\midrule
$q\equiv1\pmod4$ & $c_{n,q}=1$ & $c_{n,q}=2$ & $c_{n,q}=2$\\
$q\equiv3\pmod4$ & $c_{n,q}=1$ & $c_{n,q}=2$ & $c_{n,q}=0$\\
\bottomrule
\end{tabular}
\end{center}
In particular, $N(n,q)=0$ when $q\equiv3\pmod4$ and $n\equiv2\pmod4$.

For odd $n$ the constraint also relates $N$ and $\Nx$. If $n$ is odd, the
only possible constant value of $\eta(P_A'(a))$ is $\kappa^{\binom n2}$,
while the extended criterion asks for the value
$\eta(P_A'(a))=\eta(-1)=\kappa$. These two values agree when $\kappa=1$ or
when $\binom n2$ is odd, that is, when $n\equiv3\pmod 4$. Hence, for odd
$n$,
\begin{equation}\label{eq:NxN}
\Nx(n,q)=
\begin{cases}
N(n,q)&\text{if }q\equiv1\pmod4\text{ or }n\equiv3\pmod4,\\
0&\text{if }q\equiv3\pmod4\text{ and }n\equiv1\pmod4.
\end{cases}
\end{equation}

\subsection{A test for constancy}
We use the following standard identity.

\begin{lemma}\label{lem:fourier}
Let $X$ be a non-empty finite set, and let $t_x\in\{1,-1\}$ for $x\in X$.
Then
\[
2^{1-|X|}\sum_{\substack{S\subseteq X\\|S|\text{ even}}}\ \prod_{x\in S}t_x=
\begin{cases}1&\text{if }t\text{ is constant on }X,\\0&\text{otherwise.}\end{cases}
\]
\end{lemma}

\begin{proof}
The sum on the left equals
$\frac12\bigl(\prod_{x}(1+t_x)+\prod_x(1-t_x)\bigr)$, because the terms
with $|S|$ odd cancel. The first product is $2^{|X|}$ if all $t_x=1$ and
$0$ otherwise, and the second is $2^{|X|}$ if all $t_x=-1$ and $0$
otherwise.
\end{proof}

\section{The expansion}\label{sec:expansion}

In this section we express products of the signs $\eta(P_A'(a))$ through
character sums of polynomials. For disjoint finite sets
$S,W\subseteq\F_q$, put
\[
\Pi(S,W)=\prod_{a\in S}\ \prod_{b\in W}(a-b).
\]
Up to sign, this is the resultant of $P_S$ and $P_W$.

\begin{lemma}\label{lem:split}
Let $A\subseteq\F_q$ be finite, let $S\subseteq A$, and put
$W=A\setminus S$. Then
\[
\prod_{a\in S}\eta\bigl(P_A'(a)\bigr)=\kappa^{\binom{|S|}2}\,\eta\bigl(\Pi(S,W)\bigr)
\qquad\text{and}\qquad
\eta\bigl(\Pi(S,W)\bigr)=\kappa^{|S||W|}\,\eta\bigl(\Pi(W,S)\bigr).
\]
\end{lemma}

\begin{proof}
For $a\in S$, the number $P_A'(a)$ is the product of the differences
$a-b$ with $b\in S\setminus\{a\}$ and of the differences $a-b$ with
$b\in W$. Over all $a\in S$, the differences of the first kind pair up:
each unordered pair $\{a,b\}\subseteq S$ contributes
$(a-b)(b-a)=-(a-b)^2$, whose character is $\kappa$. The differences of the
second kind give $\Pi(S,W)$. This proves the first identity. The second
holds because each of the $|S||W|$ factors changes sign when $a$ and $b$
are exchanged, and $\eta(-1)=\kappa$.
\end{proof}

For a finite set $W\subseteq\F_q$, the \emph{character sum of $W$} is
\[
c_W=\sum_{x\in\F_q}\eta\bigl(P_W(x)\bigr).
\]
The terms with $x\in W$ vanish. So $c_W$ is the sum of the $q-|W|$ signs
$\eta(P_W(x))$, $x\notin W$. For $|W|\le2$ these sums are known exactly:
$c_\emptyset=q$, $c_{\{b\}}=\sum_x\eta(x-b)=0$, and
$c_{\{b,b'\}}=\sum_x\eta\bigl((x-b)(x-b')\bigr)=-1$ for $b\ne b'$
(see~\cite[Theorem~5.48]{LN}). For $|W|\ge3$, Weil's bound for the monic
squarefree polynomial $P_W$ applies~\cite[Theorem~5.41]{LN}. In all cases,
\begin{equation}\label{eq:weil}
|c_W|\le(|W|-1)\sqrt q\qquad\text{for every non-empty finite }W\subseteq\F_q.
\end{equation}

To sum over $S$ we need elementary symmetric functions. For a vector $x$,
let $e_s(x)$ denote the $s$-th elementary symmetric function of its
entries. Let $\ell\ge0$ and $c$ be integers with $|c|\le\ell$ and
$c\equiv\ell\pmod2$. All vectors in $\{1,-1\}^\ell$ with entry sum $c$
have exactly $(\ell+c)/2$ entries equal to $1$, so they have the same
elementary symmetric functions. We denote the $s$-th of them by
$K_s(\ell,c)$. Explicitly,
\[
K_s(\ell,c)=\sum_{j=0}^{s}(-1)^j\binom{(\ell-c)/2}{j}\binom{(\ell+c)/2}{s-j},
\]
a Krawtchouk polynomial in $c$.

\begin{lemma}\label{lem:sumS}
Let $W\subseteq\F_q$ have $w$ elements, and let $s\ge0$. Then
\[
\sum_{\substack{S\subseteq\F_q\setminus W\\|S|=s}}\eta\bigl(\Pi(S,W)\bigr)=K_s(q-w,c_W).
\]
\end{lemma}

\begin{proof}
For $x\notin W$, put $z_x=\eta(P_W(x))\in\{1,-1\}$. Then
$\eta(\Pi(S,W))=\prod_{a\in S}\eta(P_W(a))=\prod_{a\in S}z_a$. So the sum
is $e_s(z)$, where $z$ is a $\pm1$ vector of length $q-w$ with entry sum
$c_W$.
\end{proof}

For $s,w\ge0$ we write
\[
\cS(s,w)=\sum_{\substack{S,W\subseteq\F_q\text{ disjoint}\\|S|=s,\ |W|=w}}\eta\bigl(\Pi(S,W)\bigr)
=\sum_{|W|=w}K_s(q-w,c_W),
\]
where the second expression follows from Lemma~\ref{lem:sumS}. By the
second identity of Lemma~\ref{lem:split}, we also have
$\cS(s,w)=\kappa^{sw}\,\cS(w,s)$.

\begin{proposition}[Exact expansion]\label{prop:expansion}
For every $n\ge1$,
\[
N(n,q)=2^{1-n}\sum_{\substack{0\le j\le n\\j\text{ even}}}\kappa^{\binom j2}\,\cS(j,n-j).
\]
In particular, $N(n,q)$ is determined by $q$ and by the values of the
character sums $c_W$ with $|W|\le n/2$.
\end{proposition}

\begin{proof}
Let $A$ be an $n$-set. By Lemma~\ref{lem:fourier} with
$t_a=\eta(P_A'(a))$, the indicator that these signs are constant equals
$2^{1-n}$ times the sum of $\prod_{a\in S}\eta(P_A'(a))$ over the subsets
$S\subseteq A$ of even size. By Lemma~\ref{lem:split}, this product is
$\kappa^{\binom{|S|}2}\eta(\Pi(S,A\setminus S))$. Summing over all $n$-sets
$A$ and grouping by $j=|S|$ gives the formula, since the pairs
$(S,A\setminus S)$ run over all disjoint pairs of sizes $j$ and $n-j$.

For the second statement, let $m=\min(j,n-j)$. If $m=n-j$, then
$\cS(j,n-j)$ is a sum of the numbers $K_j(q-m,c_W)$ over the $m$-sets $W$.
Otherwise, $\cS(j,n-j)=\kappa^{j(n-j)}\cS(n-j,j)$ is a sum of the numbers
$K_{n-j}(q-m,c_W)$ over the $m$-sets $W$. In both cases only character
sums $c_W$ with $|W|=m\le n/2$ occur.
\end{proof}

The same exchange of the two sets is the key step in
Section~\ref{sec:equid}.

\section{Equidistribution}\label{sec:equid}

In this section we prove the quantitative form of Theorem~\ref{thm:main},
and we deduce Corollary~\ref{cor:count-intro} and
Theorem~\ref{thm:exist}. Recall the function
$f(n)=\lfloor n/2\rfloor-1+\sqrt{\lceil n/2\rceil}$ from
Section~\ref{sec:intro}. For $2\le n\le q$, the parameter of the theorem
is
\[
\varphi=\frac{f(n)\sqrt q}{q-n+1}.
\]
Since $f(n)\approx n/2$, we have $\varphi\approx n/(2\sqrt q)$ when $n$ is
small compared with $q$.

\begin{theorem}\label{thm:equid}
Let $2\le n\le q$, and suppose that $\varphi\le1$. Let $\ba$ be a
uniformly random tuple of $n$ distinct elements of $\F_q$. Then for every
consistent vector $\varepsilon$,
\[
\Bigl|\Pr[\tau=\varepsilon]-2^{1-n}\Bigr|\le\varphi^{\lceil n/2\rceil}.
\]
Consequently, the relative error satisfies
$\bigl|2^{n-1}\Pr[\tau=\varepsilon]-1\bigr|\le\frac12(4\varphi)^{n/2}$.
\end{theorem}

The relative error is about $(2n/\sqrt q)^{n/2}$, so it is small as soon
as $\sqrt q$ is somewhat larger than $2n$. The following lemma turns this
into explicit conditions.

\begin{lemma}\label{lem:params}
Let $n\ge2$.
\begin{enumerate}
\item[(a)] $(n-1)/2\le f(n)\le3n/4$.
\item[(b)] If $n\le\sqrt q/7$, then $\varphi<1/8$.
\item[(c)] If $\sqrt q\ge4f(n)+1$, then $n\le q$ and $\varphi\le1/4$. This
holds in particular if $q\ge16n^2$.
\end{enumerate}
\end{lemma}

\begin{proof}
(a) Since $\sqrt{\lceil n/2\rceil}\ge1$, we have
$f(n)\ge\lfloor n/2\rfloor\ge(n-1)/2$. For the upper bound, use
$\lfloor n/2\rfloor\le n/2$ and $\lceil n/2\rceil\le(n+1)/2$. They give
$f(n)\le n/2-1+\sqrt{(n+1)/2}$, and $\sqrt{(n+1)/2}\le n/4+1$ because
$(n+1)/2\le n^2/16+n/2+1$.

(b) By (a), $\varphi\le3n\sqrt q/\bigl(4(q-n+1)\bigr)$, so it suffices to
show that $6n\sqrt q<q-n+1$. On the one hand, $6n\sqrt q\le6q/7$. On the
other hand, $n\le\sqrt q/7\le q/7$, so $q-n+1>6q/7$.

(c) Put $t=\sqrt q$. Then $t^2-4f(n)t=t\bigl(t-4f(n)\bigr)\ge t\ge4f(n)+1$,
and $4f(n)+1\ge2n-1\ge n-1$ by (a). Hence $4f(n)\sqrt q\le q-n+1$, that is,
$\varphi\le1/4$. Moreover, $q\ge(4f(n)+1)^2\ge(2n-1)^2\ge n$. Finally, if
$q\ge16n^2$, then $\sqrt q\ge4n\ge3n+1\ge4f(n)+1$ by (a).
\end{proof}

Theorem~\ref{thm:main} follows: if $2\le n\le\sqrt q/7$, then $n\le q$ and
$\varphi<1/8$ by Lemma~\ref{lem:params}(b), and Theorem~\ref{thm:equid}
bounds the relative error by $\frac12(4\varphi)^{n/2}<\frac12\cdot2^{-n/2}$.

\subsection{Reduction to correlations}
For $I\subseteq[n]$, write $\tau_I=\prod_{i\in I}\tau_i$ and
$\varepsilon_I=\prod_{i\in I}\varepsilon_i$. Expanding the indicator
$\one[\tau=\varepsilon]=\prod_{i=1}^n\frac{1+\varepsilon_i\tau_i}{2}$ and
taking expectations gives
\begin{equation}\label{eq:fourier}
\Pr[\tau=\varepsilon]=2^{-n}\sum_{I\subseteq[n]}\varepsilon_I\,\E[\tau_I].
\end{equation}
The term $I=\emptyset$ equals $2^{-n}$. So does the term $I=[n]$, because
$\tau_{[n]}=\kappa^{\binom n2}=\varepsilon_{[n]}$ by~\eqref{eq:constraint}
and the consistency of $\varepsilon$. These two terms form the main term
$2^{1-n}$. Call $\E[\tau_I]$ a \emph{proper correlation} if
$1\le|I|\le n-1$. By~\eqref{eq:fourier}, Theorem~\ref{thm:equid} will
follow once we show that every proper correlation is at most
$\varphi^{\lceil n/2\rceil}$ in absolute value.

\subsection{Elementary symmetric functions of nearly balanced vectors}
Fix a set $W$ of $w$ elements, and let $S$ be a uniformly random $s$-subset
of $\F_q\setminus W$. By Lemma~\ref{lem:sumS},
\[
\E\bigl[\eta(\Pi(S,W))\bigr]=\frac{K_s(q-w,c_W)}{\binom{q-w}{s}}.
\]
The numerator is a sum of $\binom{q-w}s$ terms, each equal to $\pm1$, and
we need it to be much smaller than the number of terms. This can happen
only if the signs $\eta(P_W(x))$ nearly cancel, and by~\eqref{eq:weil}
they do: their sum $c_W$ is at most $(w-1)\sqrt q$ in absolute value. The
next lemma quantifies the saving. Suppose that $\ell\le q$ signs sum to at
most $\Lambda\sqrt q$ in absolute value. Their $s$-th elementary symmetric
function has $\binom\ell s\le q^s/s!$ terms, and the lemma bounds it by
$q^s/s!$ times $\bigl((\Lambda+\sqrt s)/\sqrt q\bigr)^s$. Informally, each
of the $s$ chosen entries gains a factor $\sqrt q$, except for the
imbalance $\Lambda$ and a fluctuation of order $\sqrt s$. Unlike the bound
of~\cite[Lemma~5.3]{LZ}, which is proved by a saddle-point estimate, the
lemma has the explicit constant $1$ and holds for sets $W$ of any size.

\begin{lemma}\label{lem:esym}
Let $\ell\ge0$ and $c$ be integers with $|c|\le\ell\le q$ and
$c\equiv\ell\pmod 2$, and suppose that $|c|\le\Lambda\sqrt q$ for some
$\Lambda\ge0$. Then for every $s\ge0$,
\[
|K_s(\ell,c)|\le\frac{q^{s/2}(\Lambda+\sqrt s)^s}{s!}.
\]
\end{lemma}

\begin{proof}
For power series $F$ and $G$ in $z$, where $G$ has non-negative
coefficients, write $F\preceq G$ if each coefficient of $F$ is at most the
corresponding coefficient of $G$ in absolute value. This relation is
preserved by products.

Let $x\in\{1,-1\}^\ell$ have entry sum $c$, so that $K_s(\ell,c)=e_s(x)$.
Replacing $x$ by $-x$ multiplies $e_s(x)$ by $(-1)^s$, so we may assume
that $c\ge0$. Let $M_+=(\ell+c)/2$ and $M_-=(\ell-c)/2$ be the numbers of
entries equal to $1$ and to $-1$. Then $M_+-M_-=c\le\Lambda\sqrt q$ and
$M_-\le\ell/2\le q/2$. The generating function of the numbers $e_s(x)$
splits into a balanced part and a drift:
\[
\sum_{s\ge0}e_s(x)z^s=(1+z)^{M_+}(1-z)^{M_-}=(1-z^2)^{M_-}(1+z)^{c}.
\]
The coefficients of $(1-z^2)^{M_-}$ are $\pm\binom{M_-}j$, and
$\binom{M_-}j\le(q/2)^j/j!$. The coefficients of $(1+z)^c$ are
$\binom cr\le(\Lambda\sqrt q)^r/r!$. Hence
$(1-z^2)^{M_-}\preceq e^{qz^2/2}$ and $(1+z)^c\preceq e^{\Lambda\sqrt q\,z}$.
Let $Z$ be a standard normal random variable. Then
$e^{qz^2/2}=\E\bigl[e^{\sqrt q\,Zz}\bigr]$, and therefore
\[
\sum_{s\ge0}e_s(x)z^s\preceq\E\Bigl[e^{\sqrt q(\Lambda+Z)z}\Bigr]
=\sum_{s\ge0}\frac{q^{s/2}\,\E\bigl[(\Lambda+Z)^s\bigr]}{s!}\,z^s.
\]
It remains to bound $\E[(\Lambda+Z)^s]$ for $s\ge1$. By Minkowski's
inequality in $L^s$,
\[
\E\bigl[(\Lambda+Z)^s\bigr]\le\E\bigl[(\Lambda+|Z|)^s\bigr]\le\bigl(\Lambda+\|Z\|_s\bigr)^s.
\]
Let $2r$ be whichever of $s$ and $s+1$ is even. Then
$\|Z\|_s\le\|Z\|_{2r}=\bigl((2r-1)(2r-3)\cdots1\bigr)^{1/(2r)}\le\sqrt{2r-1}\le\sqrt s$.
\end{proof}

\subsection{Bounding a correlation}
By the second identity of Lemma~\ref{lem:split}, a correlation can be
computed by averaging over $W$ instead of $S$, and the choice matters.
Consider $|I|=1$, so that $S=\{a_i\}$ and $|W|=n-1$. Averaging
over $S$ gives $c_W/(q-n+1)$, and by~\eqref{eq:weil} this may be as large
as about $n/\sqrt q$. The $n$ sets $I$ of size $1$ then contribute up to
about $n^2/(2\sqrt q)$ to the relative error, which is small only when
$n=o(q^{1/4})$; this is the range of~\cite{LZ}. Averaging over $W$ instead
means fixing the single point $T=\{a_i\}$. Then $c_T=0$, the vector of
signs $\eta(x-a_i)$ is exactly balanced, and Lemma~\ref{lem:esym} with
$s=n-1$ gives a bound of about $(n/q)^{(n-1)/2}$.

In general, we fix the smaller of the two sets and average over the larger
one. The exponent in Lemma~\ref{lem:esym} is then the size of the larger
set, which is at least $n/2$, while the imbalance $\Lambda$ is controlled by
the size of the smaller set, which is at most $n/2$.

\begin{lemma}\label{lem:corr}
Let $I\subseteq[n]$ with $1\le|I|\le n-1$, let $m=\max(|I|,n-|I|)$, and
let $k=n-m$. Then
\[
\bigl|\E[\tau_I]\bigr|\le\left(\frac{(k-1+\sqrt m)\sqrt q}{q-n+1}\right)^m.
\]
\end{lemma}

\begin{proof}
Let $S=\{a_i:i\in I\}$ and $W=\{a_j:j\notin I\}$. Let $B$ be the larger
and $T$ the smaller of the two sets $S$ and $W$, so that $|B|=m$ and
$|T|=k$; note that $k\ge1$. By Lemma~\ref{lem:split}, $\tau_I$ equals
$\eta(\Pi(B,T))$ times a sign that depends only on $n$, $|I|$ and $q$.
Hence
\[
\bigl|\E[\tau_I]\bigr|=\bigl|\E\bigl[\eta(\Pi(B,T))\bigr]\bigr|.
\]

Condition on $T$. Since $\ba$ is a uniformly random tuple of distinct
elements, $B$ is then a uniformly random $m$-subset of $\F_q\setminus T$.
So Lemma~\ref{lem:sumS}, with the roles of $S$ and $W$ played by $B$ and
$T$, gives
\[
\E\bigl[\eta(\Pi(B,T))\bigm|T\bigr]=\frac{K_m(q-k,c_T)}{\binom{q-k}{m}}.
\]
By~\eqref{eq:weil}, $|c_T|\le(k-1)\sqrt q$. So Lemma~\ref{lem:esym}, with
$\ell=q-k$ and $\Lambda=k-1$, bounds the numerator by
$q^{m/2}(k-1+\sqrt m)^m/m!$. The denominator is
\[
\binom{q-k}m=\frac{(q-k)(q-k-1)\cdots(q-n+1)}{m!}\ge\frac{(q-n+1)^m}{m!},
\]
because each of the $m$ factors in the numerator is at least $q-n+1$.
Dividing, we see that the conditional expectation is at most
$\bigl((k-1+\sqrt m)\sqrt q/(q-n+1)\bigr)^m$ in absolute value, for every
value of $T$. Hence the same bound holds for $\E[\eta(\Pi(B,T))]$, which
is the average of the conditional expectations.
\end{proof}

\subsection{Proof of Theorem~\ref{thm:equid}}
Let $1\le|I|\le n-1$, and let $m$ and $k=n-m$ be as in
Lemma~\ref{lem:corr}. The base of the bound in Lemma~\ref{lem:corr} is
$g(m)\sqrt q/(q-n+1)$, where $g(m)=n-m-1+\sqrt m$. The function $g$ is
decreasing for $m\ge1$, since its derivative is $-1+1/(2\sqrt m)<0$.
Moreover, $m\ge\lceil n/2\rceil$, because $m$ is the larger of two
numbers with sum $n$. Hence
\[
g(m)\le g\bigl(\lceil n/2\rceil\bigr)=\lfloor n/2\rfloor-1+\sqrt{\lceil n/2\rceil}=f(n),
\]
so the base is at most $\varphi$. Since $\varphi\le1$ and
$m\ge\lceil n/2\rceil$, Lemma~\ref{lem:corr} gives
$|\E[\tau_I]|\le\varphi^m\le\varphi^{\lceil n/2\rceil}$.

There are $2^n-2$ proper correlations, so~\eqref{eq:fourier} gives
\[
\Bigl|\Pr[\tau=\varepsilon]-2^{1-n}\Bigr|\le\bigl(1-2^{1-n}\bigr)\varphi^{\lceil n/2\rceil}\le\varphi^{\lceil n/2\rceil}.
\]
For the relative error, multiply by $2^{n-1}$ and use
$\varphi^{\lceil n/2\rceil}\le\varphi^{n/2}$, which holds because
$\varphi\le1$. This gives $2^{n-1}\varphi^{n/2}=\frac12(4\varphi)^{n/2}$.
\qed

\begin{remark}[The limit of the method]\label{rem:limit}
The largest proper correlations in Lemma~\ref{lem:corr} are those with
$|I|$ close to $n/2$. There are about $2^n/\sqrt n$ of them, and each is
bounded by about $\varphi^{n/2}$, where $\varphi\approx n/(2\sqrt q)$.
Their total contribution to the relative error is small only if
$4\varphi<1$, that is, roughly when $\sqrt q>2n$. Weil's bound alone cannot
do better: for $|T|\approx n/2$ it allows $|c_T|\approx n\sqrt q/2$, and
then $K_m(q-k,c_T)$ can be as large as Lemma~\ref{lem:esym} permits. Going
beyond $q\approx4n^2$ would require cancellation among the sums $c_T$ as
$T$ varies.
\end{remark}

\subsection{Counting and existence}

\begin{corollary}\label{cor:count}
Let $2\le n\le q$, and suppose that $\varphi\le1$. Then
\[
\Bigl|N(n,q)-c_{n,q}\,2^{1-n}\binom qn\Bigr|\le c_{n,q}\,\binom qn\,\varphi^{\lceil n/2\rceil}.
\]
For odd $n$, the same bound holds for $\Nx(n,q)$ if $q\equiv1\pmod4$ or
$n\equiv3\pmod 4$; otherwise $\Nx(n,q)=0$.
\end{corollary}

\begin{proof}
The set $\{a_1,\dots,a_n\}$ of a uniformly random tuple $\ba$ is a
uniformly random $n$-set. So $N(n,q)/\binom qn$ is the sum of
$\Pr[\tau=\varepsilon]$ over the consistent constant vectors $\varepsilon$,
of which there are $c_{n,q}$. Apply Theorem~\ref{thm:equid} to each of
them. The statement about $\Nx$ follows from~\eqref{eq:NxN}.
\end{proof}

Corollary~\ref{cor:count-intro} is the case $n\le\sqrt q/7$: there the
relative error is at most $2^{-n/2-1}$, by Theorem~\ref{thm:main}.

\begin{proof}[Proof of Theorem~\ref{thm:exist}]
Put $n=L$. By Lemma~\ref{lem:params}(c), $n\le q$ and $\varphi\le1/4$. The
vector $(1,\dots,1)$ is consistent: if $q\equiv1\pmod4$, then $\kappa=1$,
and if $q\equiv3\pmod4$, then $4\mid L$ because $L$ is admissible, so
$\binom L2$ is even. By Theorem~\ref{thm:equid},
\[
\Pr\bigl[\tau=(1,\dots,1)\bigr]\ge2^{1-n}\Bigl(1-\tfrac12(4\varphi)^{n/2}\Bigr)\ge2^{-n}>0.
\]
So some $n$-set $A$ has $\eta(P_A'(a))=1$ for all $a\in A$, and
Lemma~\ref{lem:criteria}(1) gives a self-dual code $\GRS_{L/2}(A,v)$ of
length $L$. GRS codes are MDS.
\end{proof}

\begin{remark}[Earlier results]\label{rem:prior}
Li and Zhou~\cite[Theorem~6.3]{LZ} proved that, as $n\to\infty$ with
$n=o(q^{1/4})$, the counts of Corollary~\ref{cor:count} hold with relative
error $o(1)$, for both residue classes of $q$; their proof gives the error
$O(n^2/\sqrt q)$. Corollary~\ref{cor:count} extends the range to all
$n\le\sqrt q/7$, with explicit constants, and improves the error to at
most $\frac12(4\varphi)^{n/2}$, which is about $(2n/\sqrt q)^{n/2}$.
Theorem~\ref{thm:equid}, which describes the distribution of all
consistent sign vectors, and the exact results of
Sections~\ref{sec:proj}--\ref{sec:classif} have no counterpart
in~\cite{LZ}.

Many other papers construct MDS self-dual codes of special lengths, often
of order $q$, for special values of $q$; see~\cite{Yan,ZF,FZXF} and the
references there. Those results and Theorem~\ref{thm:exist} are of
different types: the former reach lengths of order $q$ for special pairs
$(q,L)$, while Theorem~\ref{thm:exist} covers every admissible length up to
$\sqrt q/4$ for every odd $q$.
\end{remark}

\section{The projective line}\label{sec:proj}

In this section we prove Theorem~\ref{thm:proj-intro}. The idea is to view
the evaluation sets of GRS codes and of extended GRS codes of the same
length as two kinds of subsets of the projective line
$\PP^1=\F_q\cup\{\infty\}$, where $\infty$ plays the role of the extra
coordinate. In homogeneous coordinates the two criteria of
Lemma~\ref{lem:criteria} become a single condition, and this condition is
visibly invariant under $PGL_2(\F_q)$. The invariance is known: Fang,
Zhang, Xia and Fu~\cite{FZXF} used it to show that every self-dual extended
GRS code of length less than $q+1$ comes from a self-dual GRS code of the
same length. The homogeneous formulation below makes it immediate.

\subsection{Signs on the projective line}
For $u,v\in\F_q^2$, write $[u,v]=u_1v_2-u_2v_1$ for the determinant of the
matrix with columns $u$ and $v$. We represent $x\in\F_q$ by the vector
$v_x=(x,1)$ and $\infty$ by $v_\infty=(1,0)$. Then
\begin{equation}\label{eq:brackets}
[v_a,v_b]=a-b,\qquad[v_a,v_\infty]=-1,\qquad[v_\infty,v_b]=1\qquad(a,b\in\F_q).
\end{equation}

Let $S\subseteq\PP^1$ be a finite set. Choose, for each $x\in S$, a
non-zero vector $u_x\in\F_q^2$ that represents the point $x$, and put
\[
t_x=\eta\Bigl(\prod_{y\in S\setminus\{x\}}[u_x,u_y]\Bigr)\qquad(x\in S).
\]
The individual signs $t_x$ depend on the choice of the vectors $u_x$, but
for sets of even size their constancy does not.

\begin{lemma}\label{lem:projsigns}
Let $S\subseteq\PP^1$ have even size $m$.
\begin{enumerate}
\item[(a)] Whether $t_x$ is constant on $S$ does not depend on the choice of the
representatives $u_x$.
\item[(b)] Let $g\in GL_2(\F_q)$, acting on $\PP^1$ by Möbius transformations.
Then $t$ is constant on $S$ if and only if it is constant on $g(S)$.
\item[(c)] Take $u_x=v_x$ for all $x\in S$. If $\infty\notin S$, then
$t_a=\eta(P_S'(a))$ for $a\in S$. If $\infty\in S$ and
$A=S\setminus\{\infty\}$, then $t_a=\eta(-P_A'(a))$ for $a\in A$, and
$t_\infty=1$.
\end{enumerate}
\end{lemma}

\begin{proof}
(a) Replace $u_x$ by $\lambda u_x$ for one point $x$ and some
$\lambda\in\F_q^*$. The sign $t_x$ involves $m-1$ brackets that contain
$u_x$, so it is multiplied by $\eta(\lambda)^{m-1}=\eta(\lambda)$; here we
use that $m-1$ is odd. Every other sign $t_y$ involves exactly one such
bracket, $[u_y,u_x]$, so it is also multiplied by $\eta(\lambda)$. So all
signs change by the same factor, and constancy is preserved. Any two
choices of representatives differ by a sequence of such changes.

(b) The point $g(x)$ is represented by the vector $gu_x$, and
$[gu,gv]=\det(g)\,[u,v]$. With these representatives, every sign of $g(S)$
is the corresponding sign of $S$ multiplied by $\eta(\det g)^{m-1}$. By
(a), the choice of representatives does not matter.

(c) This follows from~\eqref{eq:brackets}. If $\infty\notin S$, then
$t_a=\eta\bigl(\prod_{b\in S\setminus\{a\}}(a-b)\bigr)=\eta(P_S'(a))$. If
$\infty\in S$, then for $a\in A$ the bracket with $\infty$ contributes the
factor $-1$, so $t_a=\eta(-P_A'(a))$, and
$t_\infty=\eta\bigl(\prod_{b\in A}1\bigr)=1$.
\end{proof}

Let $m$ be even, and let $\cS_m$ be the family of $m$-sets
$S\subseteq\PP^1$ on which $t$ is constant. By
Lemma~\ref{lem:projsigns}(c), a set $S$ with $\infty\notin S$ lies in
$\cS_m$ if and only if $\eta(P_S'(a))$ does not depend on $a\in S$. A set
$S$ with $\infty\in S$ lies in $\cS_m$ if and only if the common value of
the signs is $t_\infty=1$, that is, if and only if $A=S\setminus\{\infty\}$
satisfies $\eta(-P_A'(a))=1$ for all $a\in A$. Hence
\[
|\cS_m|=N(m,q)+\Nx(m-1,q),
\]
and the members of $\cS_m$ that contain $\infty$ are counted by
$\Nx(m-1,q)$. Both criteria of Lemma~\ref{lem:criteria} are thus one
condition on $\PP^1$. This is the familiar view of extended GRS codes as
GRS codes evaluated at points of the projective line.

\begin{lemma}\label{lem:mobius}
Let $m$ be even. The group $PGL_2(\F_q)$ permutes the members of $\cS_m$.
\end{lemma}

\begin{proof}
This is Lemma~\ref{lem:projsigns}(b), since $PGL_2(\F_q)$ is the image of
$GL_2(\F_q)$ in the group of permutations of $\PP^1$.
\end{proof}

\subsection{Counting incidences}

\begin{proof}[Proof of Theorem~\ref{thm:proj-intro}]
The group $PGL_2(\F_q)$ acts transitively on $\PP^1$, and by
Lemma~\ref{lem:mobius} it permutes the members of $\cS_m$. Hence every
point of $\PP^1$ lies in the same number $d$ of members of $\cS_m$. The
members that contain $\infty$ are counted by $\Nx(m-1,q)$, so
$d=\Nx(m-1,q)$. Counting the pairs $(x,S)$ with $x\in S\in\cS_m$ in two
ways gives $(q+1)d=m|\cS_m|$, that is,
\[
(q+1)\,\Nx(m-1,q)=m\bigl(N(m,q)+\Nx(m-1,q)\bigr),
\]
which is the stated identity. For the second statement, let $L\le q$ be
even, and take $m=L$. Then $q+1-m\ge1$, so $N(L,q)>0$ if and only if
$\Nx(L-1,q)>0$. By Lemma~\ref{lem:criteria}, this is the claim.
\end{proof}

For $m=2$ the identity can be checked directly: both sides equal $q(q-1)$
if $q\equiv1\pmod4$, and both vanish if $q\equiv3\pmod4$.

\begin{corollary}\label{cor:even}
Let $n$ be odd, and assume that $q\equiv1\pmod4$ or $n\equiv3\pmod4$. Then
\[
N(n+1,q)=\frac{q-n}{n+1}\,N(n,q).
\]
\end{corollary}

\begin{proof}
Apply Theorem~\ref{thm:proj-intro} with $m=n+1$, and use~\eqref{eq:NxN},
which gives $\Nx(n,q)=N(n,q)$ under the stated assumption.
\end{proof}

\section{Exact counts}\label{sec:exact}

\subsection{Lengths up to seven}
For $n\le6$, the expansion of Proposition~\ref{prop:expansion} involves
only character sums $c_W$ with $|W|\le2$. These are $c_\emptyset=q$,
$c_{\{b\}}=0$ and $c_{\{b,b'\}}=-1$, so each $\cS(j,n-j)$ is an explicit
polynomial in $q$. Evaluating the Krawtchouk polynomials gives the
following result. The case $n=2$ is immediate: $N(2,q)=\binom q2$ if
$q\equiv1\pmod4$, and $N(2,q)=0$ if $q\equiv3\pmod4$.

\begin{proposition}\label{prop:small}
For $3\le n\le6$ and every odd prime power $q$, the number $N(n,q)$ is
given by Table~\ref{tab:small}.
\end{proposition}

\begin{table}[ht]
\centering
\renewcommand{\arraystretch}{1.35}
\begin{tabular}{@{}lll@{}}
\toprule
$n$ & $q\equiv1\pmod4$ & $q\equiv3\pmod4$\\
\midrule
$3$ & $\dfrac{q(q-1)(q-5)}{24}$ & $\dfrac{q(q-1)(q+1)}{24}$\\
$4$ & $\dfrac{q(q-1)(q-3)(q-5)}{96}$ & $\dfrac{q(q-1)(q+1)(q-3)}{96}$\\
$5$ & $\dfrac{q(q-1)(q-3)(q^2-6q+53)}{1920}$ & $\dfrac{q(q-1)(q+1)(q-3)(q-7)}{1920}$\\
$6$ & $\dfrac{q(q-1)(q-3)(q-5)(q^2-6q+53)}{11520}$ & $0$\\
\bottomrule
\end{tabular}
\caption{The number $N(n,q)$ of evaluation sets for $3\le n\le6$.}
\label{tab:small}
\end{table}

By~\eqref{eq:NxN}, the rows $n=3$ and $n=5$ also give $\Nx(n,q)$, except
that $\Nx(5,q)=0$ for $q\equiv3\pmod4$. The row $n=4$ follows from the
row $n=3$ by Corollary~\ref{cor:even}. So does the row $n=6$ for
$q\equiv1\pmod4$; for $q\equiv3\pmod4$, the zero in that row comes from
$c_{6,q}=0$ (Section~\ref{sec:prelim}).

\subsection{Length eight}
For $n=7$, the expansion also involves the character sums of $3$-sets. Let
$W=\{b_1,b_2,b_3\}$, put $d=b_2-b_1$ and $\lambda=(b_3-b_1)/d$, and
substitute $x=b_1+dy$. Then
\[
c_W=\eta(d)\,a_\lambda,\qquad\text{where}\qquad a_\lambda=\sum_{y\in\F_q}\eta\bigl(y(y-1)(y-\lambda)\bigr).
\]
The number $a_\lambda$, for $\lambda\ne0,1$, is minus the trace of
Frobenius of the Legendre elliptic curve $y^2=x(x-1)(x-\lambda)$ over
$\F_q$. Each $\lambda\in\F_q\setminus\{0,1\}$ arises from exactly $q(q-1)$
ordered triples $(b_1,b_2,b_3)$, half of them with $\eta(d)=1$, and every
$3$-set has six orderings. Hence, for every function $F$,
\begin{equation}\label{eq:legendre}
\sum_{|W|=3}F(c_W)=\frac{q(q-1)}{12}\sum_{\lambda\ne0,1}\bigl(F(a_\lambda)+F(-a_\lambda)\bigr).
\end{equation}
In particular, only even moments of $a_\lambda$ occur. Put
\[
S_2(q)=\sum_{\lambda\ne0,1}a_\lambda^2\qquad\text{and}\qquad S_4(q)=\sum_{\lambda\ne0,1}a_\lambda^4.
\]

\begin{lemma}\label{lem:S2}
For every odd prime power $q$, we have $S_2(q)=(q-3)(q+1)$.
\end{lemma}

\begin{proof}
Define $a_\lambda$ by the same formula for all $\lambda\in\F_q$. Expanding
the square and summing over $\lambda$ first, we obtain
\[
\sum_{\lambda\in\F_q}a_\lambda^2=\sum_{x,y\in\F_q}\eta\bigl(x(x-1)y(y-1)\bigr)\sum_{\lambda\in\F_q}\eta\bigl((x-\lambda)(y-\lambda)\bigr).
\]
The inner sum equals $q-1$ if $x=y$ and $-1$ otherwise, that is, it
equals $q\,\one[x=y]-1$. Hence the total is
\[
q\sum_{x\in\F_q}\eta\bigl(x(x-1)\bigr)^2-\Bigl(\sum_{x\in\F_q}\eta\bigl(x(x-1)\bigr)\Bigr)^2.
\]
The first sum equals $q-2$, because $\eta(x(x-1))^2=1$ for $x\ne0,1$. The
second sum equals $-1$, by the evaluation of quadratic character sums of
quadratic polynomials~\cite[Theorem~5.48]{LN}. So the total is
$q(q-2)-1=q^2-2q-1$. Finally, $a_0=\sum_{y\ne0}\eta(y-1)=-\kappa$ and
$a_1=\sum_{y\ne1}\eta(y)=-1$, so removing $\lambda=0,1$ subtracts $2$, and
$q^2-2q-3=(q-3)(q+1)$.
\end{proof}

\begin{proposition}\label{prop:N7}
For every odd prime power $q$,
\[
N(7,q)=\frac{q(q-1)\bigl(F_q+35\,S_4(q)\bigr)}{322560},
\]
where $F_q=q^5-20q^4+50q^3-720q^2+6469q-12900$ if $q\equiv1\pmod4$, and
$F_q=q^5-20q^4+50q^3+120q^2-251q-300$ if $q\equiv3\pmod4$.
\end{proposition}

\begin{proof}
Apply Proposition~\ref{prop:expansion} with $n=7$. The terms $j=0$, $2$
and $6$ involve the character sums of sets with at most two elements,
which are known. The term $j=4$ equals $\cS(4,3)=\sum_{|W|=3}K_4(q-3,c_W)$.
Here $K_4(q-3,c)$ is a polynomial of degree $4$ in $c$, so
by~\eqref{eq:legendre} this term is a combination of $q-2$, $S_2(q)$ and
$S_4(q)$ with coefficients that are polynomials in $q$. Inserting
Lemma~\ref{lem:S2} and collecting terms gives the formula. We carried out
this last computation with a computer algebra system, separately for the
two values of $\kappa$.
\end{proof}

For primes, the fourth moment $S_4$ is given by a trace formula. For even
$k\ge4$, let $\operatorname{Tr}_k(p)$ denote the trace of the Hecke
operator $T_p$ on the space $S_k(\Gamma_0(4))$ of cusp forms, and let
\[
G_k(s,p)=\sum_{j=0}^{(k-2)/2}(-1)^j\binom{k-2-j}{j}p^js^{k-2j-2}.
\]
Then, for every odd prime $p$,
\begin{equation}\label{eq:ahlgren}
\operatorname{Tr}_k(p)=-3-\sum_{\lambda=2}^{p-1}G_k(a_\lambda,p);
\end{equation}
see~\cite[Proposition~2.1]{FOP}, and~\cite{Ahl} for the connection between
traces of Hecke operators on $\Gamma_0(4)$ and the Legendre family. Only even powers of $a_\lambda$ occur in $G_k$. For
$k=4$ the space $S_4(\Gamma_0(4))$ is zero, and~\eqref{eq:ahlgren} gives
Lemma~\ref{lem:S2} again for primes. For $k=6$ the space
$S_6(\Gamma_0(4))$ is spanned by the newform $f_6$ described after
Theorem~\ref{thm:N7-intro}, whose Fourier coefficients are the numbers
$b(m)$, and~\eqref{eq:ahlgren} gives
\begin{equation}\label{eq:S4}
S_4(p)=2p^3-4p^2-9p-3-b(p).
\end{equation}

\begin{proof}[Proof of Theorem~\ref{thm:N7-intro}]
Insert~\eqref{eq:S4} into Proposition~\ref{prop:N7}. By~\eqref{eq:NxN} with
$n=7\equiv3\pmod4$, we have $\Nx(7,p)=N(7,p)$, so $N(7,p)$ counts the
evaluation sets of self-dual extended GRS codes of length $8$. The formula
for $N(8,p)$ is Corollary~\ref{cor:even} with $n=7$.
\end{proof}

For example, $b(7)=-88$ gives $N(7,7)=1$; the unique set is $\F_7$ itself.
The values $b(11)=540$ and $b(13)=-418$ give $N(7,11)=N(7,13)=0$, while
$b(17)=594$ gives $N(7,17)=136$.

\begin{remark}[Computations]\label{rem:exact-checks}
Table~\ref{tab:small} and Proposition~\ref{prop:N7} agree with
exhaustive enumeration for all odd prime powers $q\le31$. The identity~\eqref{eq:S4} was checked directly for all
primes $p<800$. For prime powers $q=p^r$, replacing $b(p)$
in~\eqref{eq:S4} by $\alpha^r+\beta^r$, where $\alpha$ and $\beta$ are the
roots of $X^2-b(p)X+p^5$, gives the correct value of $N(7,q)$ for
$q=9,25,27$; we have not proved this in general.
\end{remark}

\section{Which lengths occur}\label{sec:classif}

In this section we prove Theorem~\ref{thm:classif-intro}. We first reduce
it to the positivity of $N(n,q)$ for odd $n$.

\begin{lemma}\label{lem:reduce}
Let $L$ be even with $L\le q+1$, and put $n=L-1$. If $L$ is admissible,
then a self-dual GRS code or a self-dual extended GRS code of length $L$
over $\F_q$ exists if and only if $N(n,q)>0$. If $L$ is not admissible,
neither exists.
\end{lemma}

\begin{proof}
If $L$ is not admissible, no self-dual code of length $L$ exists, by
Remark~\ref{rem:admissible}. Let $L$ be admissible. Then $q\equiv1\pmod4$
or $n=L-1\equiv3\pmod4$, so $\Nx(n,q)=N(n,q)$ by~\eqref{eq:NxN}. A
self-dual extended GRS code of length $L$ exists if and only if
$\Nx(n,q)>0$. If $L\le q$, a self-dual GRS code of length $L$ exists if and
only if $N(L,q)>0$, and by Theorem~\ref{thm:proj-intro} this happens if
and only if $\Nx(n,q)>0$.
\end{proof}

So we must find all odd prime powers $q$ and all odd $n$ with $3\le n\le13$
and $n\le q$ such that $N(n,q)=0$. For $n=3$ and $n=5$,
Table~\ref{tab:small} shows that $N(3,q)=0$ only for $q=5$, and that
$N(5,q)=0$ only for $q=3$ and $q=7$. The pair $(q,n)=(3,5)$ violates
$n\le q$, and for $(q,L)=(7,6)$ the length is not admissible. For the
remaining values $n\in\{7,9,11,13\}$ we use three ranges of $q$.

\subsection{Large fields}
If $\sqrt q\ge4f(n)+1$, then $n\le q$ and $\varphi\le1/4$ by
Lemma~\ref{lem:params}(c). Since $c_{n,q}=1$ for odd $n$,
Corollary~\ref{cor:count} then gives
$N(n,q)\ge2^{1-n}\binom qn\bigl(1-\frac12(4\varphi)^{n/2}\bigr)>0$. For
$n=7,9,11,13$ the threshold $(4f(n)+1)^2$, rounded up, is $289$, $482$,
$719$ and $998$, far below $256n^2$.

\subsection{An explicit lower bound}
For moderate $q$, we bound the terms of Proposition~\ref{prop:expansion}
individually. Let $n$ be odd. For each even $j$ with $0\le j\le n-1$, put
$m=\min(j,n-j)$ and $k=\max(j,n-j)$. By the proof of
Proposition~\ref{prop:expansion},
\[
\cS(j,n-j)=\pm\sum_{|W|=m}K_k(q-m,c_W),
\]
with an explicit sign. If $m\le2$, then $c_W$ is known, and the term is an
explicit integer. If $m\ge3$, the curve $y^2=P_W(x)$ is smooth in the affine
plane, and the Hasse--Weil bound~\cite[Theorem~5.2.3]{Sti} bounds
$c_W$, which is the number of affine points minus $q$. Counting the points
at infinity of the smooth model, which are one point for odd $m$ and two
rational points for even $m$, we obtain
\[
\begin{aligned}
|c_W|&\le2\sqrt q\quad(m=3),&\qquad|c_W+1|&\le2\sqrt q\quad(m=4),\\
|c_W|&\le4\sqrt q\quad(m=5),&\qquad|c_W+1|&\le4\sqrt q\quad(m=6).
\end{aligned}
\]
Hence the term is at most $\binom qm\max_c|K_k(q-m,c)|$ in absolute value,
where $c$ runs over the integers in the corresponding interval with
$c\equiv q-m\pmod2$. For $n\le13$ only $m\le6$ occurs. Subtracting these
bounds from the exact terms gives an explicit lower bound for
$2^{n-1}N(n,q)$.

\begin{lemma}[computer-assisted]\label{lem:explicit}
The explicit lower bound for $2^{n-1}N(n,q)$ is positive for every odd
prime power $q$ with $q_0(n)\le q\le256n^2$, where $q_0(7)=19$,
$q_0(9)=31$ and $q_0(11)=q_0(13)=89$.
\end{lemma}

\begin{proof}
This is a finite computation in exact integer arithmetic, carried out for
the $1539$, $2383$, $3395$ and $4577$ odd prime powers in the respective
ranges $n\le q\le256n^2$. The bound is positive for all $q\ge q_0(n)$ in
these ranges; it fails for some $q<q_0(n)$.
\end{proof}

\subsection{Small fields}
For $q\le31$ we computed $N(n,q)$ for all $n$ by exhaustive enumeration.
Since the property counted by $N(n,q)$ is invariant under all affine maps
$x\mapsto cx+d$ with $c\ne0$, it suffices to enumerate the subsets of $\F_q$
that contain $0$ and $1$; the count is then multiplied by
$q(q-1)/(n(n-1))$. For odd $n$ with $7\le n\le13$ and $n\le q\le31$
such that $L=n+1$ is admissible, the only zeros are
\[
N(7,9)=N(7,11)=N(7,13)=N(9,13)=N(11,13)=N(13,17)=0.
\]
For the odd prime powers $q$ with $31<q<89$, we exhibited, for $n=11$ and
$n=13$, explicit $n$-sets $A\subseteq\F_q$ on which $\eta(P_A'(a))$ is
constant. Each was checked by computing $\eta(P_A'(a))$ in $\F_q$.

\begin{proof}[Proof of Theorem~\ref{thm:classif-intro}]
By Lemma~\ref{lem:reduce}, it suffices to determine the pairs with
$N(n,q)=0$, where $n=L-1$ is odd and $3\le n\le13$. For $n=3,5$ this was
done above. For $n\in\{7,9,11,13\}$, the three ranges cover all $q\ge n$:
large fields, $\sqrt q\ge4f(n)+1$, by Corollary~\ref{cor:count}; moderate
fields by Lemma~\ref{lem:explicit}, whose range $q_0(n)\le q\le256n^2$
reaches beyond $(4f(n)+1)^2$; and small fields by the enumeration and the
explicit sets. The zeros are the six pairs listed above, together with
$N(3,5)=0$. Translated back to $L=n+1$, they are the seven pairs of the
theorem.
\end{proof}

\begin{remark}\label{rem:exceptions}
Theorem~\ref{thm:classif-intro} concerns GRS and extended GRS codes. To
discuss MDS self-dual codes in general, we use the following description.
Let $k=L/2$. Every MDS
code of length $L$ and dimension $k$ has a generator matrix of the form
$(I_k\mid M)$, because every $k$ coordinates form an information set. Such
a code is self-dual if and only if $MM^{\mathsf T}=-I_k$, and it is MDS if
and only if every square submatrix of $M$ is non-singular.

At the pair $(5,4)$ there is no MDS self-dual code at all. Indeed, the
entries of $M$ are non-zero, so the first row of $M$ gives $x^2+y^2=-1=4$
with $x,y\in\F_5^*$. This is impossible, since the non-zero squares in
$\F_5$ are $1$ and $4$.

At four of the other exceptional pairs, MDS self-dual codes exist. A
computer search found the following matrices $M$; the rows are listed, and
$\F_9=\F_3[i]$ with $i^2=-1$.
\[
\begin{array}{@{}ll@{}}
(9,8): & (1,1,1{+}i,2{+}i),\ (1,2{+}i,2,1{+}i),\ (1{+}i,2,1{+}2i,2),\ (2{+}i,1{+}i,2,2)\\
(11,8): & (1,1,2,2),\ (1,5,1,7),\ (4,10,10,5),\ (5,4,9,3)\\
(13,8): & (1,1,1,3),\ (1,2,4,2),\ (1,11,2,4),\ (3,4,2,10)\\
(13,10): & (1,1,1,5,6),\ (1,3,9,3,4),\ (2,5,10,1,5),\ (3,8,9,11,7),\ (6,11,10,8,4)
\end{array}
\]
Each matrix satisfies $MM^{\mathsf T}=-I_k$, and all its square
submatrices are non-singular; we checked both facts by computer. By Theorem~\ref{thm:classif-intro}, these codes are neither GRS
codes nor extended GRS codes. We have not determined whether MDS self-dual
codes exist at the pairs $(13,12)$ and $(17,14)$.
\end{remark}

For $q\le31$, the enumeration determines all lengths of self-dual GRS and
extended GRS codes (Table~\ref{tab:spectrum}).

\begin{table}[ht]
\centering
\renewcommand{\arraystretch}{1.15}
\begin{tabular}{@{}rll@{}}
\toprule
$q$ & lengths that occur & admissible lengths that do not occur\\
\midrule
$7$ & $4,8$ & none\\
$9$ & $2,4,6,10$ & $8$\\
$11$ & $4,12$ & $8$\\
$13$ & $2,4,6,14$ & $8,10,12$\\
$17$ & $2,4,\dots,12,\ 18$ & $14,16$\\
$19$ & $4,8,12,20$ & $16$\\
$23$ & $4,8,12,16,24$ & $20$\\
$25$ & $2,4,\dots,20,\ 26$ & $22,24$\\
$27$ & $4,8,12,16,28$ & $20,24$\\
$29$ & $2,4,\dots,14,\ 18,\ 30$ & $16,20,22,24,26,28$\\
$31$ & $4,8,\dots,24,\ 32$ & $28$\\
\bottomrule
\end{tabular}
\caption{The lengths $L\le q+1$ of self-dual GRS or extended GRS codes over
$\F_q$, for $7\le q\le31$.}
\label{tab:spectrum}
\end{table}

Over $\F_{29}$ the length $18$ occurs while $16$ does not. So the set of
lengths that occur is not always an initial segment of the admissible
lengths.

\section{Further remarks and open problems}\label{sec:final}

\begin{remark}[Computations beyond the proved range]\label{rem:numerics}
We compared Theorem~\ref{thm:equid} with numerical data.
\begin{itemize}
\item We estimated the ratio $N(n,q)/(c_{n,q}2^{1-n}\binom qn)$ by Monte
Carlo sampling, with $2\cdot10^7$ samples per point. It equals $1$ within
about two standard errors for $q\in\{103,1019\}$ and
$n\in\{5,7,8,9,11,12,13,15,16\}$, and for $q=1009$ and
$n\in\{6,9,12,14,16\}$. For $q=103$ this goes up to $n\approx1.6\sqrt q$,
beyond the range of Theorem~\ref{thm:equid}.
\item All $2^{n-1}$ consistent vectors occur equally often. For $q=1019$, a
$\chi^2$ test gives the value $112$ on $127$ degrees of freedom for $n=8$,
and $517$ on $511$ degrees of freedom for $n=10$.
\item Exact counts for $q=23$ and $q=31$ deviate strongly from the
prediction only when $n$ is about $q/3$ or larger. For example,
$N(19,31)=17360$, about $32$ times the prediction.
\end{itemize}
\end{remark}

\begin{remark}[Large $n$]\label{rem:large-n}
For $q\equiv3\pmod4$, the companion paper~\cite{SK} gives a bound that
holds for all $n$. With $\lambda(t)=t/2+\sqrt{1+t^2/4}$, it states that
$N(n,q)\le\inf_{t>0}\lambda(t)^qt^{-n}\le(eq/2n)^n$ for odd $n$, and twice
this quantity for $n\equiv0\pmod4$. For $n=(q-1)/2$, this is
$e^{(c+o(1))q}$ with $c=\frac34\ln3-\frac12\ln2\approx0.4774$, while
$\binom qn=e^{(\ln2+o(1))q}$.
\end{remark}

\begin{question}\label{q:final}
\begin{enumerate}
\item[(a)] Does the conclusion of Theorem~\ref{thm:main} hold for all $n$
up to $cq$ for some constant $c>0$, as Remark~\ref{rem:numerics} suggests
for $c$ somewhat below $1/3$?
\item[(b)] Is it true that, for every even $L$, the odd prime powers $q$
for which $L$ is admissible but no self-dual GRS or extended GRS code of
length $L$ exists satisfy $q\le L+O(1)$?
\end{enumerate}
\end{question}

\subsection*{Computations}
All computations used exact integer arithmetic, except for the Monte Carlo
experiments of Remark~\ref{rem:numerics}. The scripts, the explicit sets
used in Section~\ref{sec:classif}, the matrices of
Remark~\ref{rem:exceptions} and the exhaustive counts for $q\le31$ will be
made available.

\section*{Acknowledgment}
The author used an AI assistant (Claude, Anthropic) to check computations
and to help with the exposition. The author takes full responsibility for
the content of this paper.

\end{document}